%% file: main.tex
\documentclass[a4paper,11pt]{article}
\usepackage{jinstpub} 
\usepackage{lineno}
\usepackage{siunitx}
\DeclareSIUnit\electron{e\ensuremath{{}^{-}}}

\title{\boldmath Performance of a monolithic stitched sensor with timing: the ALICE ITS3 MOST}

\input{authors}

\abstract{In 2028, the ALICE experiment will install ITS3, an upgrade of its Inner Tracking System that replaces the three innermost layers with wafer-scale stitched sensors bent around the beam pipe, while the four outer layers remain unchanged. Two prototypes developed towards these detectors, the MOnolithic Stitched Sensor (MOSS) and MOnolithic Stitched Sensor with Timing (MOST), allow the study of yield dependence on circuit density, power supply segmentation, stitching for power and data transmission, performance dependence on reverse bias, charge collection, threshold uniformity, and wafer-scale data transmission.

The MOST is a sensor of \qty{259}{\milli\meter} by \qty{2.5}{\milli\meter} featuring more than \num{900000}~pixels of \qtyproduct{18 x 18}{\micro\meter}. Its pixel circuitry is designed at maximum density, where a few global power nets supply the sensor blocks through power switches, which can be used to power down malfunctioning sensor regions. It employs \qty{26}{\centi\meter} long on-chip data transmission at \qty{1}{Gb/s} with asynchronous, data-driven readout with the aim of preserving time of arrival and time over threshold. MOST test results validated the concept of power domain switching and data transmission over \qty{26}{\centi\meter} stitched lines for the implementation of the full-size, full-functionality ITS3 prototype sensor, MOSAIX.

This contribution shows the performance of the MOST, including results on its efficiency, jitter and biasing uniformity.}


\begin{document}
\maketitle
\flushbottom

\section{Introduction}
The ITS3 upgrade of the ALICE Inner Tracking System relies on thinned, wafer-scale sensors that are bent around the beam pipe, made possible by stitching, a technique that overcomes the reticle size limit. To validate this approach, two prototypes were produced: the MOSS~\cite{moss2026} and the MOST, which is the subject of this work. The MOSS is a more conservative prototype on the road towards the final ITS3 sensor, the MOSAIX. The MOST explores more experimental features, including a high integration density with power switches, power-saving asynchronous readout, and an alternative biasing scheme based on shifting the front-end reference voltage.

\begin{figure}[htbp]
    \centering
    \includegraphics[width=0.9\linewidth]{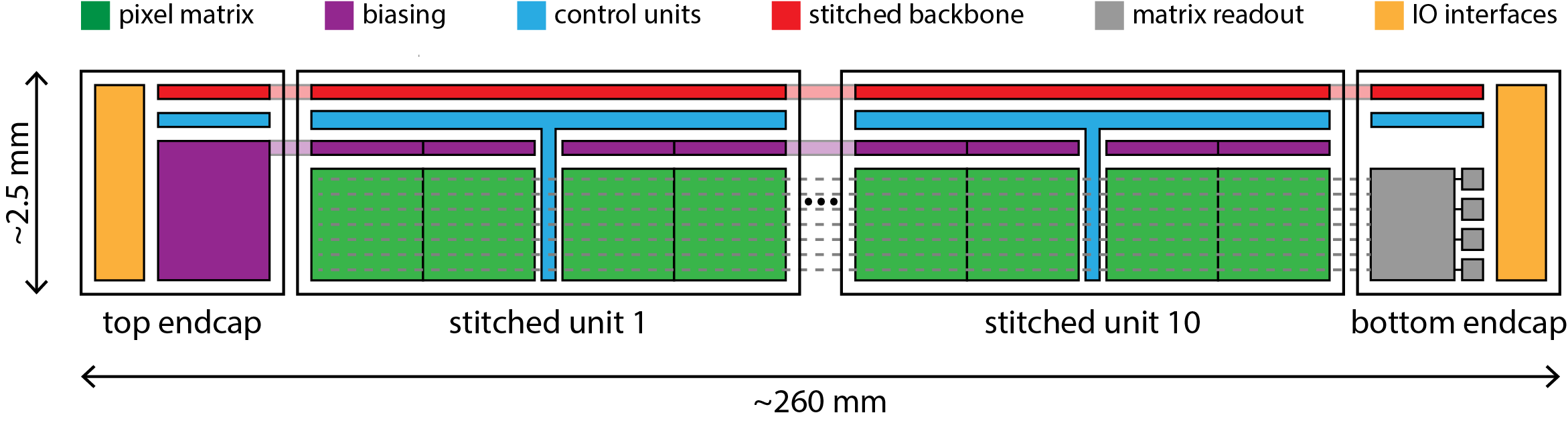}
    \caption{Schematic of the MOST architecture. Modified from~\cite{bugiel2026}.}
    \label{fig:architecture}
\end{figure}

The architecture of the MOST is shown in Figure~\ref{fig:architecture}. The sensor consists of ten identical repeated units stitched together, flanked by a top endcap and a bottom endcap. Each unit hosts four sub-matrices of \num{352}~pixel rows each, and the \num{64}~pixel columns are arranged across the width of the sensor. The MOST includes two pixel variants that differ in their sensor layout. The results in this work were obtained with the modified layout with a gap in the low-dose n-type implant at the pixel boundaries~\cite{snoeys2023}. The bias currents and voltages for the pixel front-ends are generated in the top endcap and regenerated at each sub-matrix. Control units provide the matrix configuration, while a stitched backbone serves as the global communication bus. The readout is asynchronous, with the column encoders located in the bottom endcap, which also hosts four current-mode logic drivers.

\begin{figure}[htbp]
    \centering
    \includegraphics[width=0.7\linewidth]{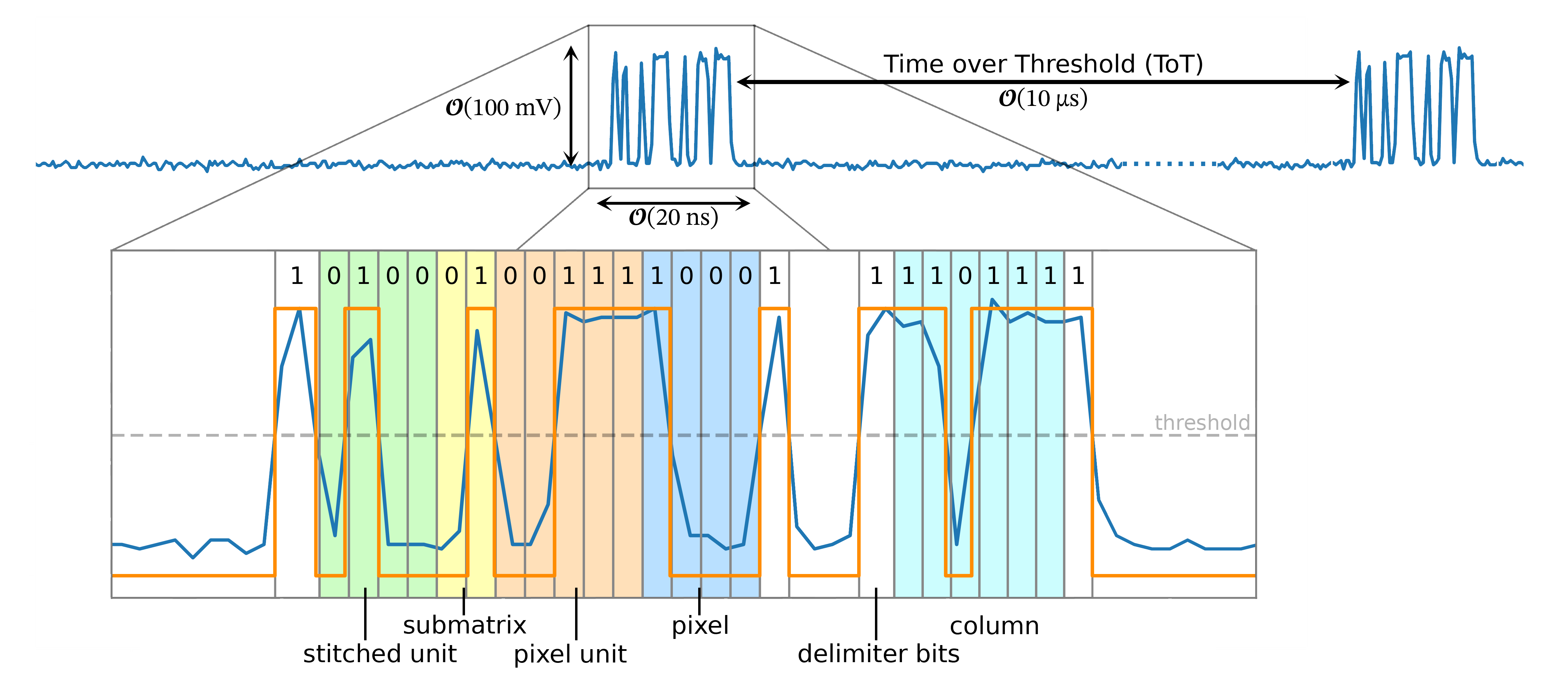}
    \caption{Example of the waveform with its encoded hit position.}
    \label{fig:waveform}
\end{figure}

Figure~\ref{fig:waveform} shows an example output waveform, which encodes the position of the hit as a series of pulses. The address consists of the stitched unit, sub-matrix, pixel unit, pixel and column ID, where the column ID is appended at the end of the readout line in the bottom endcap. The pulse train is sent out over the communication bus twice for a single hit, once when the signal rises above the threshold and once when it falls back below it. The time between the two identical pulse trains is the Time over Threshold (ToT).

\section{Power gating}
\begin{figure}[htbp]
    \centering
    \includegraphics[width=0.58\linewidth]{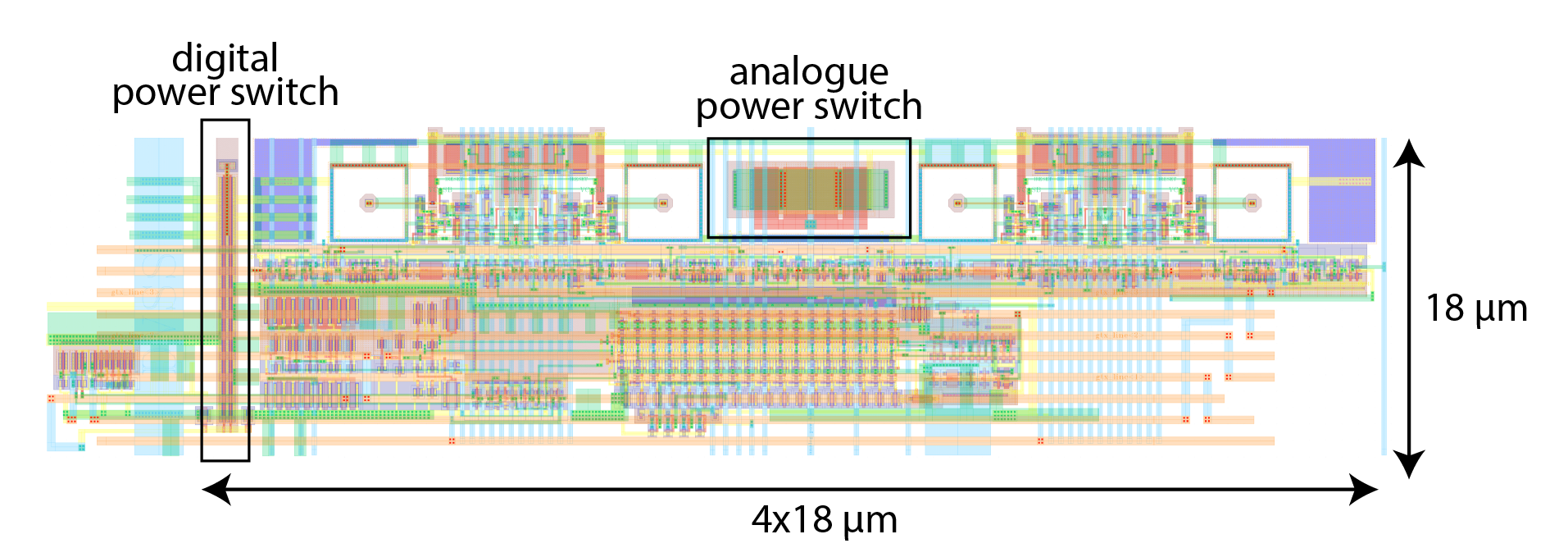}
    \qquad
    \includegraphics[width=0.35\linewidth]{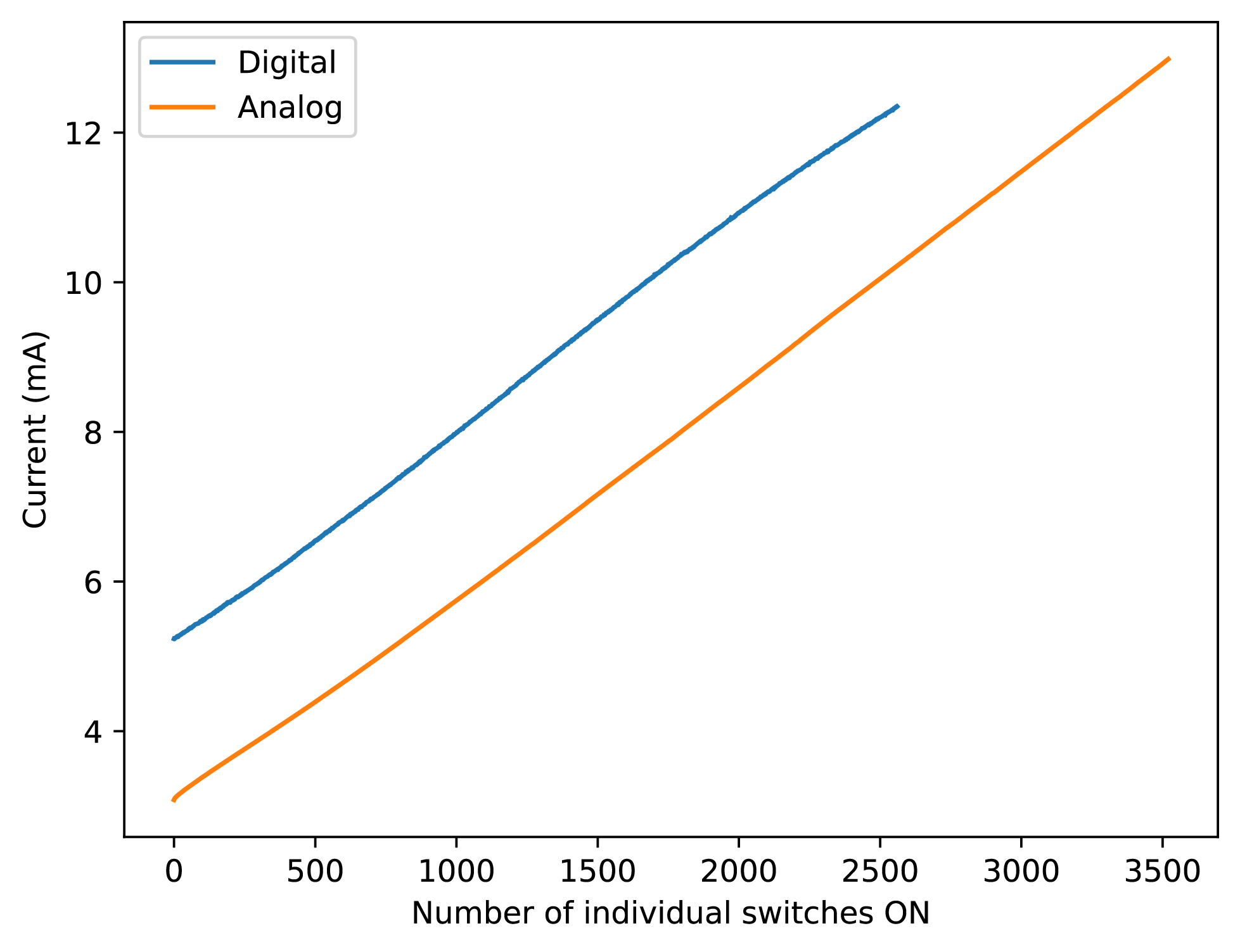}
    \caption{Power gating in the MOST. (a) Layout of the frontend electronics over one period of four pixels (modified from~\cite{piro2023front}). (b) Analogue and digital supply currents versus the number of enabled power switches.}
    \label{fig:pixelLayout}
\end{figure}

One of the features under test in the MOST is power gating. In a densely integrated wafer-scale sensor, a single defect such as a short circuit could compromise a large part of the chip. Power switches mitigate this risk by allowing faulty regions to be disconnected from the supply. The MOST implements separate analogue and digital power switches. One analogue power switch is shared by a group of four pixels, whose frontend layout is shown in Figure~\ref{fig:pixelLayout}a. Toggling this switch powers off four pixel rows at once, corresponding to 4$\times$64 = \num{256}~pixels. The digital switch powers off the digital periphery of one pixel column in the corresponding sub-matrix, i.e. 1$\times$352~pixels.

Figure~\ref{fig:pixelLayout}b shows the analogue and digital supply currents as the corresponding power switches are gradually powered on. The current increases with each additional switch, confirming that the switches control the supply of the circuitry behind them. This approach is implemented in the MOSAIX.

\section{Alternative biasing scheme}
\begin{figure}[htbp]
    \centering
    \includegraphics[width=0.4\linewidth]{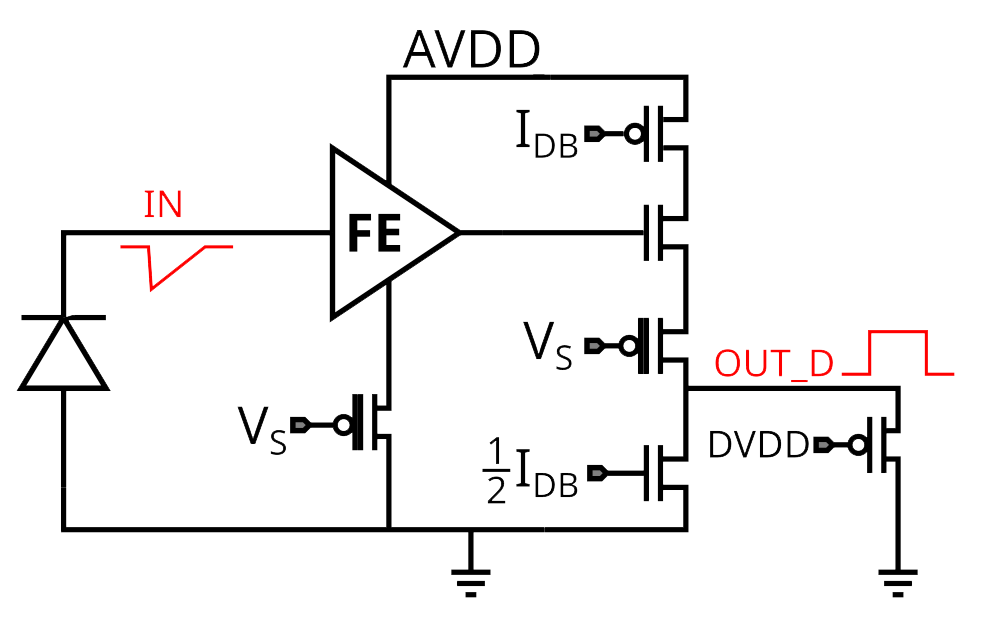}
    \qquad
    \includegraphics[width=0.45\linewidth]{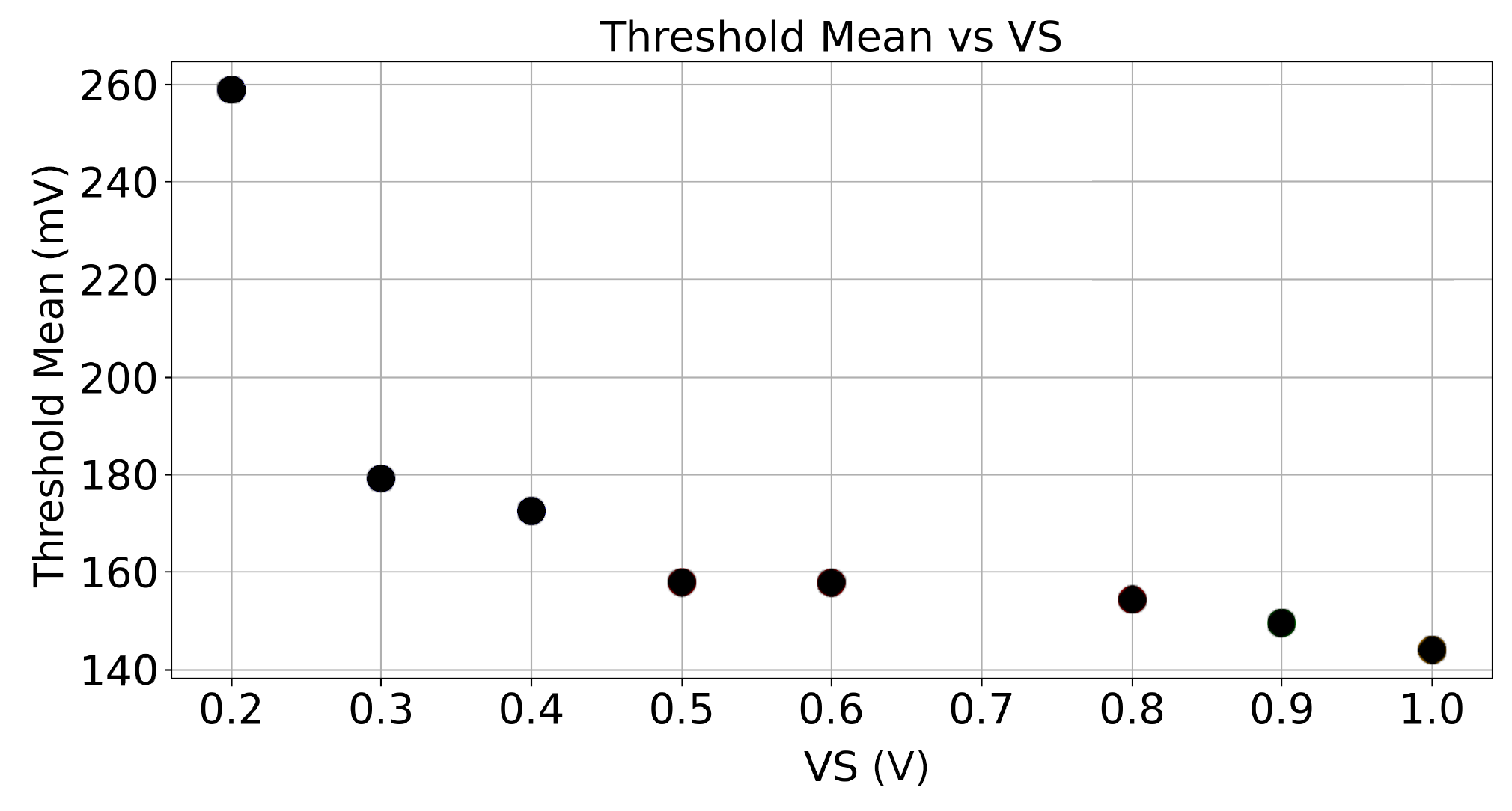}
    \caption{Alternative biasing scheme for reverse sensor biasing. (a) Circuit schematic. (b) Dependence of the threshold voltage on $V_\text{s}$. Modified from~\cite{bugiel2026}.}
    \label{fig:biasingScheme}
\end{figure}

Reverse sensor bias for this type of monolithic sensors is usually provided by applying a negative voltage to the substrate and p-wells. This constrains the transistors placed in those wells, because the bias must remain within their allowed voltage range. The MOST explores an alternative scheme, in which the bias is obtained by shifting the potential of the full front-end, including its input, through $V_\text{s}$ as shown in Figure~\ref{fig:biasingScheme}a. This increases the reverse bias across the diode, while the substrate and wells remain at ground. As expected, the sensor threshold decreases with increasing $V_\text{s}$ (Figure~\ref{fig:biasingScheme}b), since the resulting larger reverse bias improves the signal-to-noise ratio. Such an approach could simplify integration, as no negative voltage needs to be applied to the wells, but a drawback of this method is an increase in the power consumption of the chip.

\section{Timing}
\begin{figure}[htbp]
    \centering
    \includegraphics[width=0.4\linewidth]{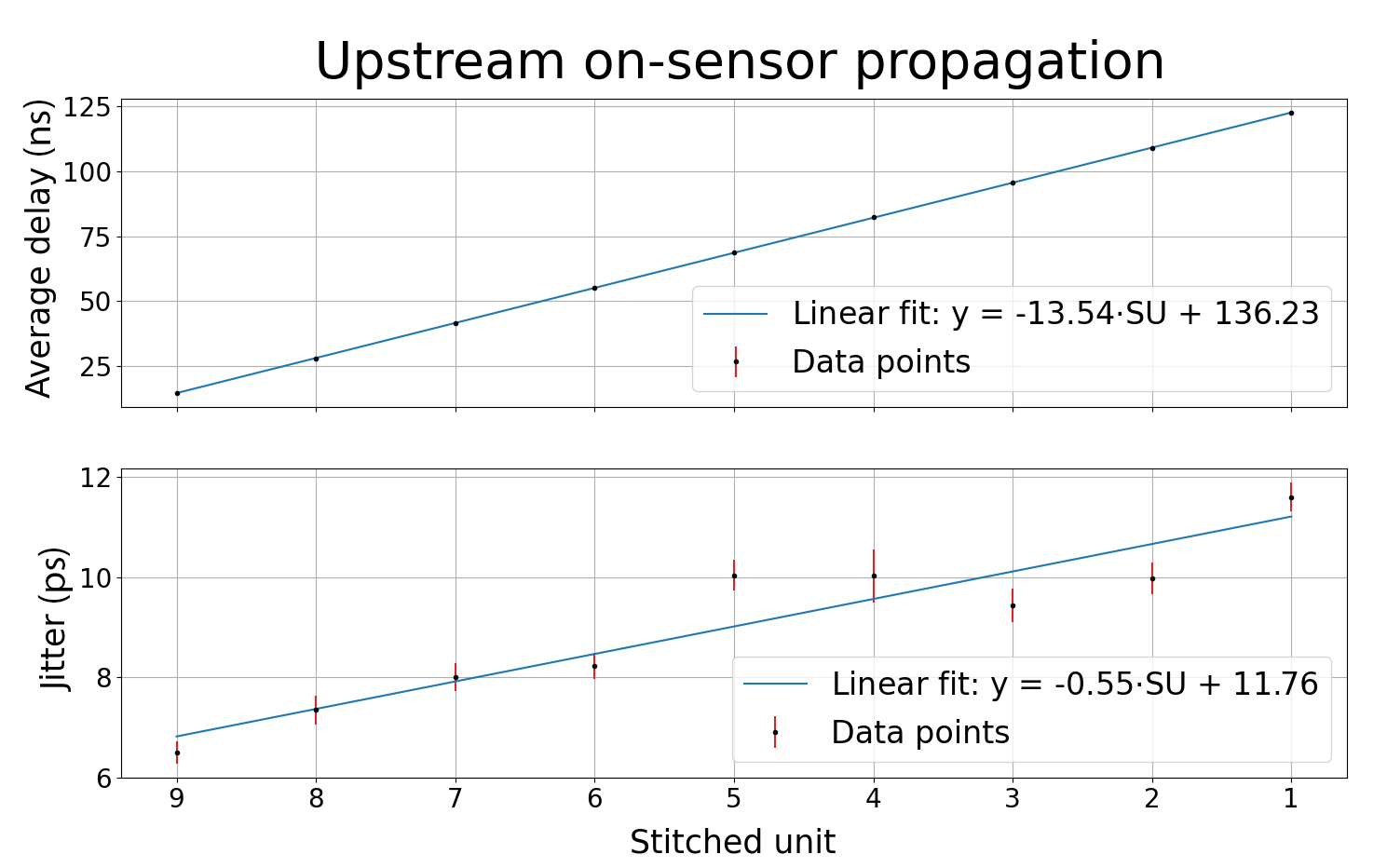}
    \qquad
    \includegraphics[width=0.4\linewidth]{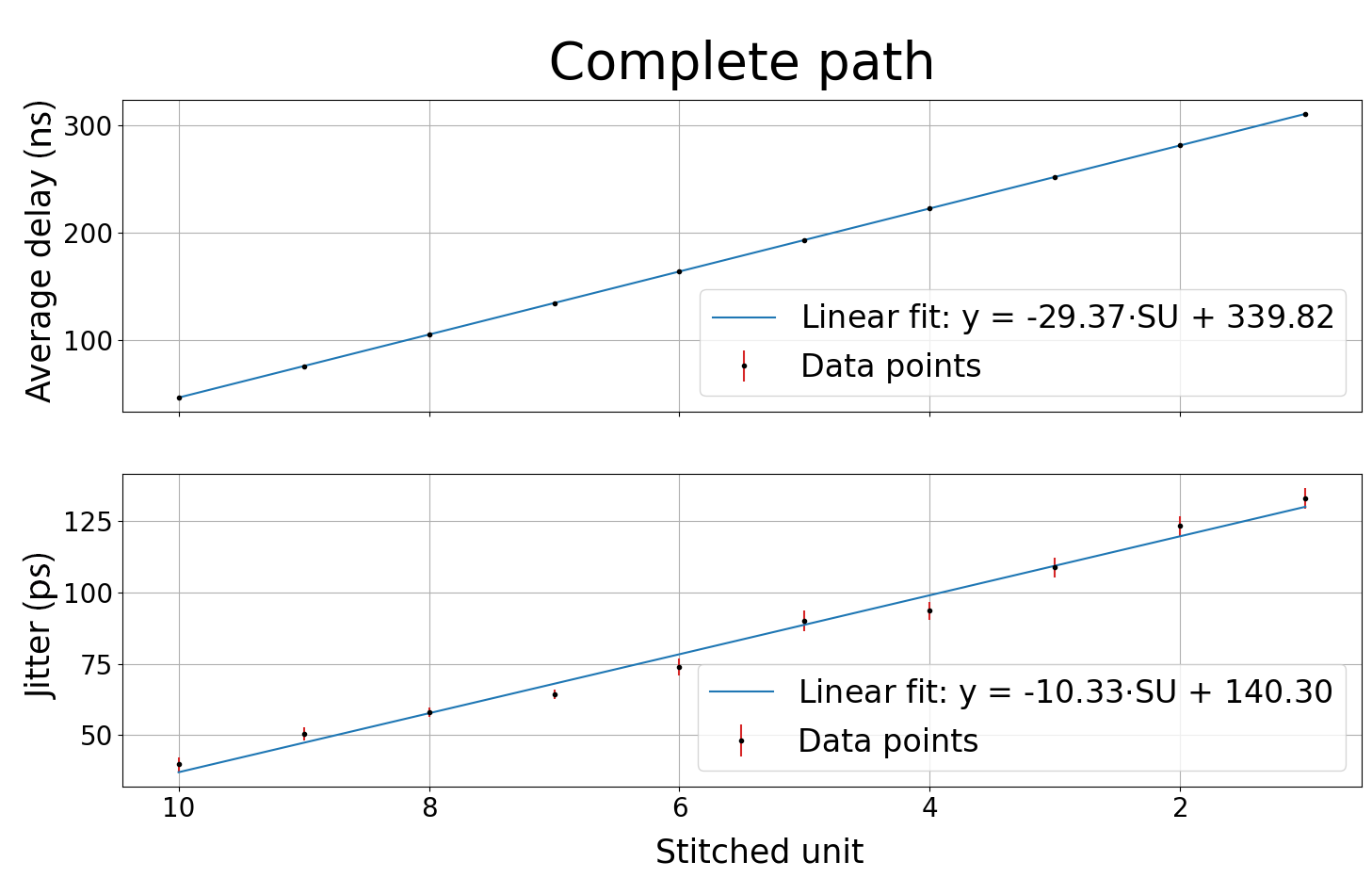}
    \caption{Average delay and jitter versus travel path for (a) the calibration pulse, reflecting the upstream on-chip propagation, and (b) the full waveform path. The x-axis is inverted.}
    \label{fig:timingPath}
\end{figure}

The asynchronous, hit-driven readout removes the need for on-chip clock distribution, saving power. Timing with such a chip requires understanding the delay between the generation of the signal by the pixel group where the hit occurred and its arrival at the periphery, as well as the jitter on this delay. This was studied by pulsing the chip from the bottom endcap and measuring the time difference $\Delta t$ between the pulse trigger and the arrival of the signal. Two paths were considered. The first is the calibration pulse alone, which travels upstream from the bottom endcap to the pulsed stitched unit (Figure~\ref{fig:timingPath}a). The second is the full path to the final output waveform, in which the resulting hit additionally travels back along the stitched backbone to the column encoders and output drivers in the bottom endcap (Figure~\ref{fig:timingPath}b).

The resulting $\Delta t$ distribution is Gaussian. The delay is defined as the mean of the fit and the jitter as its standard deviation. Both quantities are measured at each stitched unit, and therefore for different path lengths. The x-axis is inverted because higher stitched units are closer to the bottom end cap, where the pulsing and readout point is located.

In both cases, and under the measurement conditions used, delay and jitter scale linearly with path length. For the calibration pulse, the delay ranges from \qty{14}{\nano\second} to \qty{123}{\nano\second} and the jitter from \qty{6}{\pico\second} to \qty{11}{\pico\second}, from the shortest to the longest path. Including the readout path, these increase to \qtyrange{46}{310}{\nano\second} and \qtyrange{37}{130}{\pico\second}, respectively. If the noise along the path were uncorrelated, both would be expected to grow as $\sqrt{x}$, so its linear dependence on the transmission distance is unexpected. The origin of this linear scaling, as well as of the amount of jitter exceeding the simulation, is not yet understood and is under investigation.

\section{Pixel response and energy calibration}
\begin{figure}[htbp]
    \centering
    \includegraphics[width=0.4\linewidth]{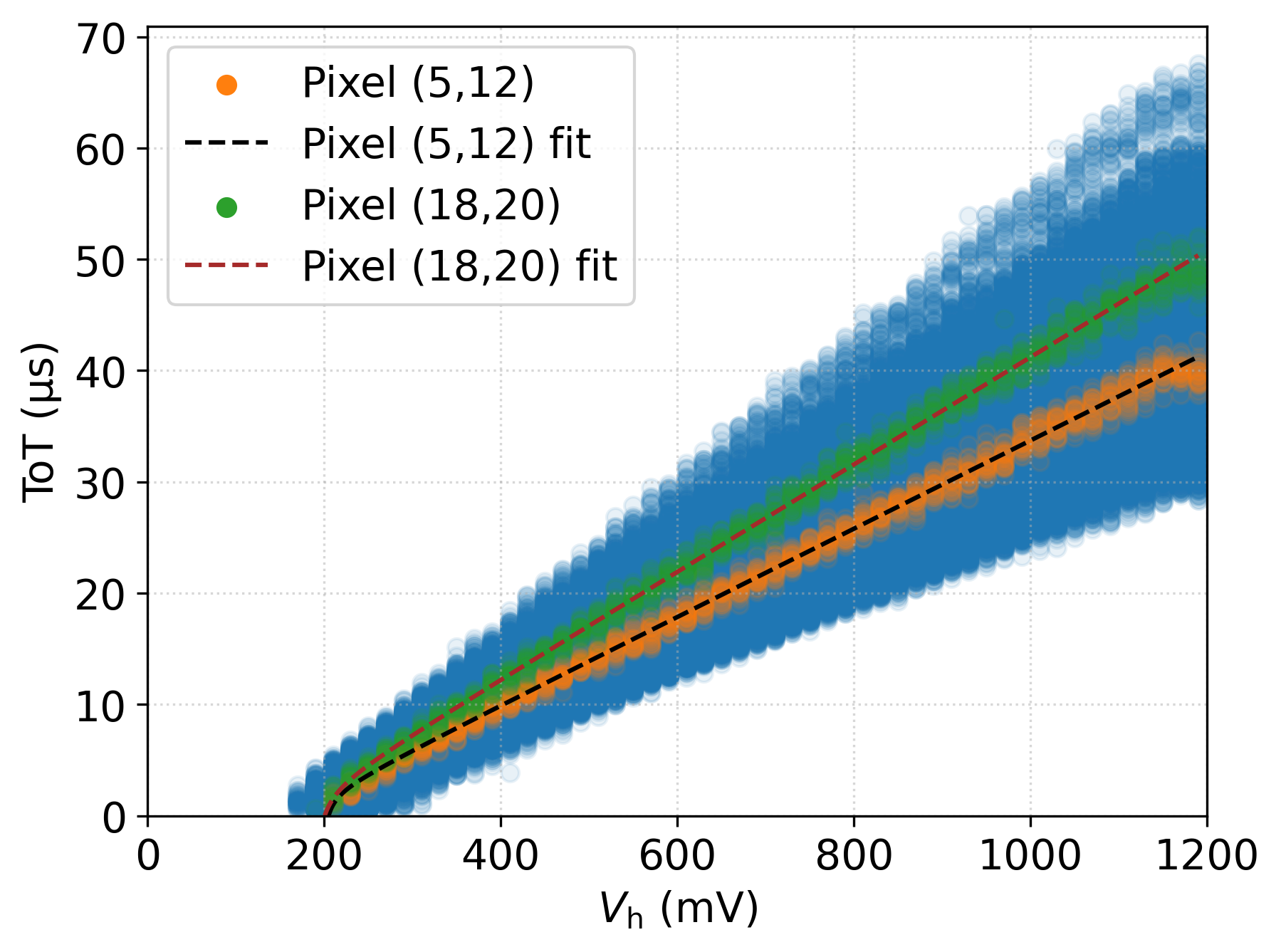}
    \qquad
    \includegraphics[width=0.4\linewidth]{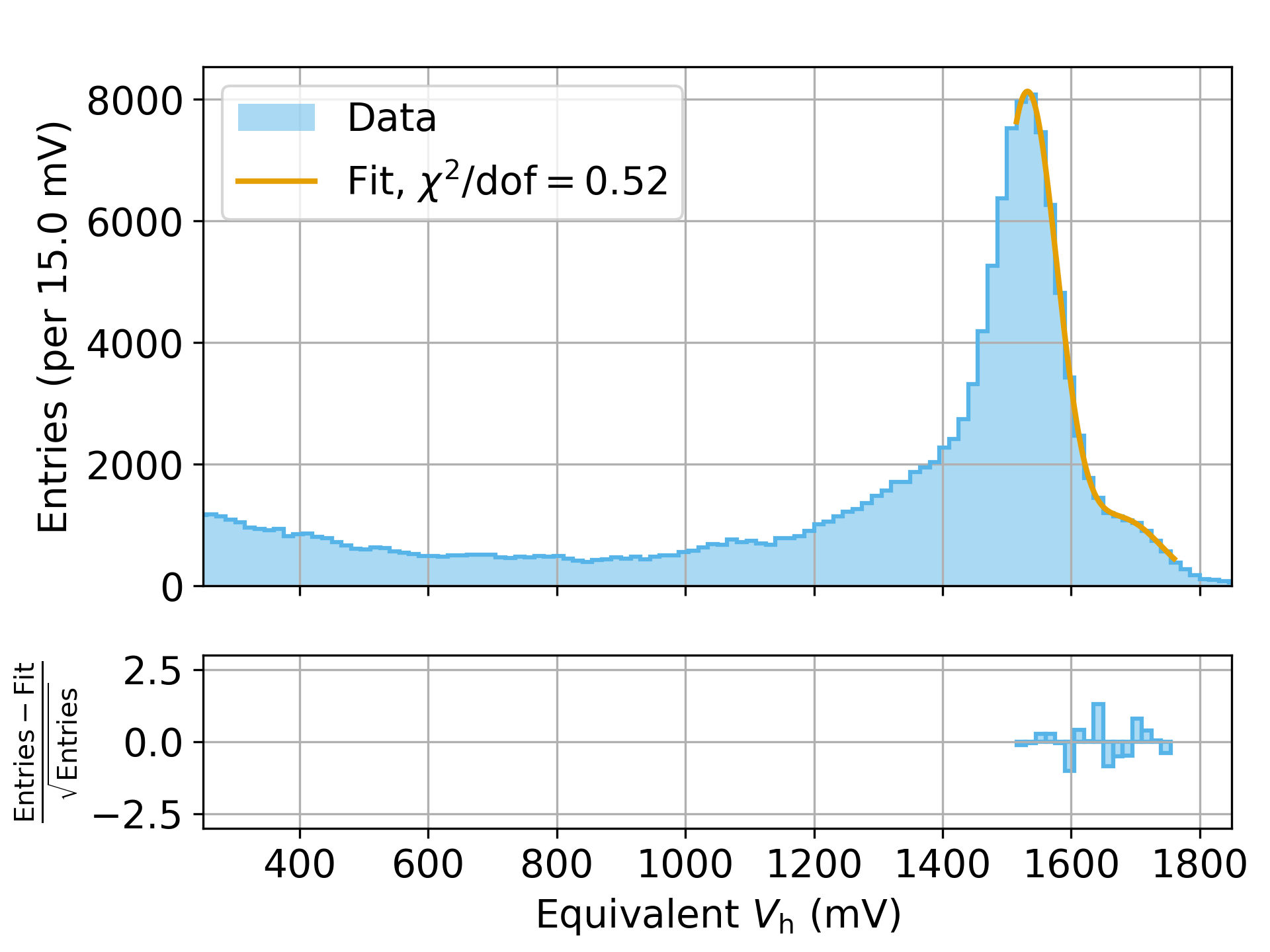}
    \caption{Pixel response and energy calibration of a full sub-matrix. (a) Time over threshold as a function of the pulsing voltage $V_\text{h}$. (b) Single-pixel cluster spectrum of a $^{55}$Fe source after equalising the pixel response.}
    \label{fig:energyCalibration}
\end{figure}

The pixel response was calibrated by measuring the time over threshold (ToT) as a function of the injected pulse amplitude $V_\text{h}$, which corresponds to an injected charge $Q_\text{inj}$. The left panel of Figure~\ref{fig:energyCalibration} shows the response of a full sub-matrix, with two pixels highlighted in different colours to illustrate the pixel-to-pixel variations. The response of each pixel was fitted with the empirical function
\begin{equation}
    \text{ToT}(Q_\text{inj}) = a\,Q_\text{inj} + b + \frac{c}{Q_\text{inj} - d}.
    \label{eq:totFit}
\end{equation}
The energy calibration was performed with X-rays from a $^{55}$Fe source. The right panel of Figure~\ref{fig:energyCalibration} shows the resulting single-pixel cluster spectrum for a full sub-matrix. The pixel-to-pixel variations were equalised by converting the ToT of each pixel to $V_\text{h}$ using its fitted response curve (Eq.~\ref{eq:totFit}), with the pixel position taken from the encoded waveform. The $K_\alpha$ and $K_\beta$ peaks are partially overlapping and were therefore fitted simultaneously with a sum of two Gaussians. Using solely the position of the $K_\alpha$ peak, a calibration factor of \qty{1.67 +- 0.01}{\electron\per\milli\volt} can be obtained.\footnote{Recent tests showed that a complete charge calibration also requires an offset, which was not included in the original presentation and is not included in this factor. This correction is applied to all threshold values quoted hereafter, including those in Figure~\ref{fig:detectionEfficiency}, which are therefore shifted to lower values in electrons compared with those shown at the conference.}

The energy resolution, defined as the full width at half maximum divided by the mean of the $K_\alpha$ peak, is \qty{6.5 +- 0.2}{\percent}. This is comparable to the resolution reported for similar sensors, namely the MOSS, \qty{7.3 +- 0.2}{\percent}~\cite{moss2026} and the Digital Pixel Test Structure (DPTS), \qty{7.42 +- 0.01}{\percent}~\cite{dpts2023}.

\section{Beam test}
The MOST was tested at the CERN SPS beam facility using a \qty{120}{GeV/c} hadron beam. Owing to the limited beam spot size, only part of the sensor could be exposed. Stitched units 9 and 10, the two closest to the readout electronics, were selected, as this represents a best-case scenario for signal integrity. The reference telescope consisted of six ALPIDE planes, providing a spatial resolution of approximately \qty{2.5}{\micro\meter} at the position of the device under test. The trigger signal was generated by the coincidence of two scintillators read out by photomultiplier tubes. Data were acquired using the EUDAQ2 framework \cite{eudaq22019} and analysed with Corryvreckan~\cite{corryvreckan2021}.

\subsection{Event filter}
During laboratory testing, multiple encoding and decoding issues were observed. One of them is a missing pixel ID, which identifies the pixel within a group of four (ID 0, 1, 2 or 3) spanning a total width of \qty{72}{\micro\meter}. This is mitigated with a central approximation: whenever the pixel ID cannot be recovered, it is set to 1. The column encoders were also found to frequently fail to append the column ID: only \qty{72}{\percent} of the column encoders of the device under test have a perfect success rate. In addition, the signal itself can be corrupted. The observed failure modes are collisions of encoded IDs, signals stuck at logical `0' or `1', and waveforms that are shorter or longer than expected. A filter module was therefore implemented to discard events showing such obvious encoding or decoding errors, rejecting about \qty{54}{\percent} of the events recorded during the beam test.

\subsection{Detection efficiency}
\begin{figure}[htbp]
    \centering
    \includegraphics[width=0.6\linewidth]{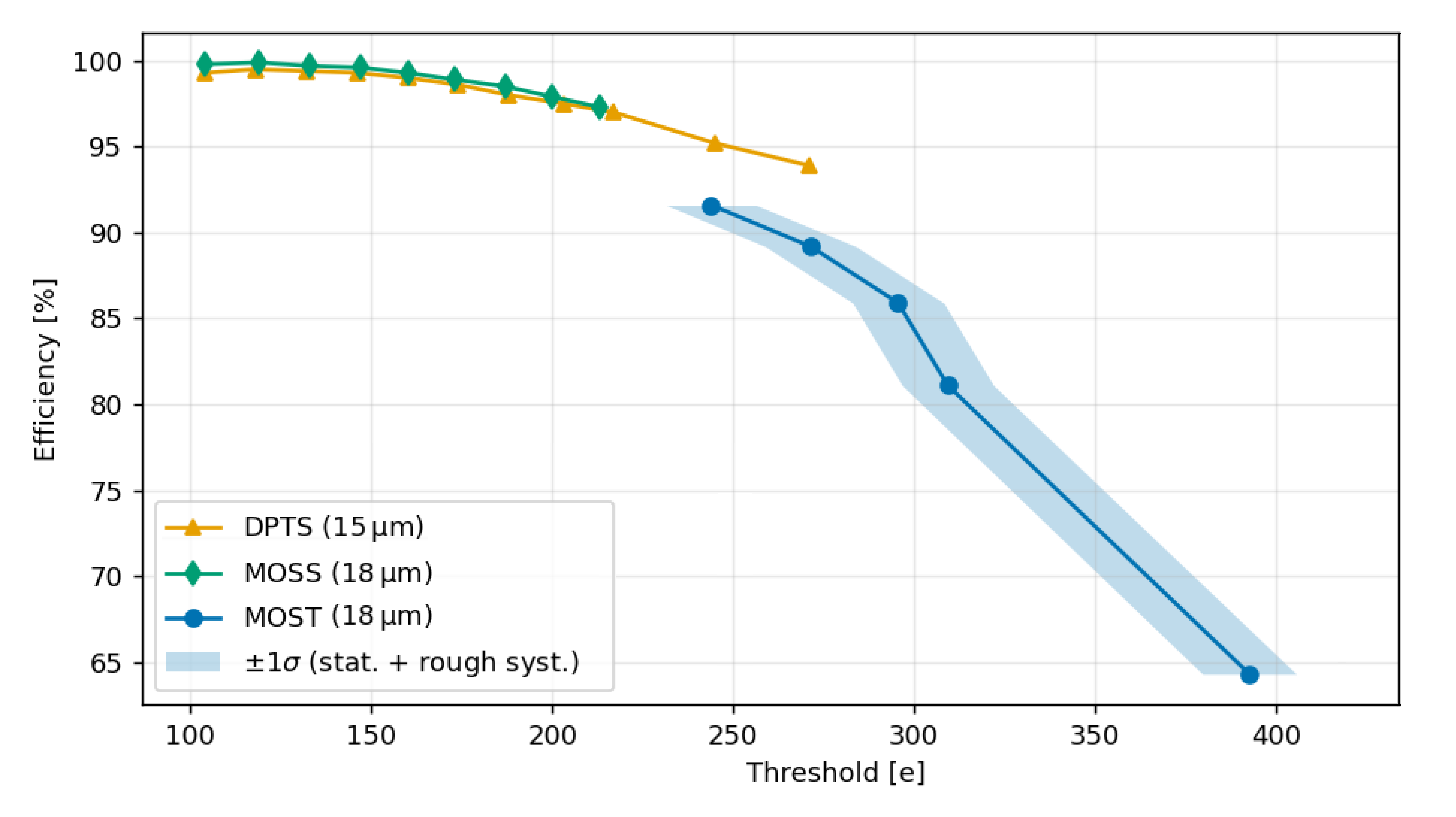}
    \caption{Detection efficiency of the MOST measured in the beam test, compared to the MOSS~\cite{moss2026} and DPTS~\cite{dpts2023}. The pixel size of each sensor is given in brackets.}
    \label{fig:detectionEfficiency}
\end{figure}

In laboratory tests, the fake-hit rate was also found to be too high for operation below a threshold setting of about \qty{185}{\milli\volt}, which corresponds to about \qty{245}{\electron}, roughly 45\% of the most probable signal of a minimum-ionising particle in this sensor (about \qty{550}{\electron}~\cite{apts2024}). The origin of the elevated fake-hit rate is still under investigation. As a consequence, all beam test measurements were performed at or above this threshold. The corresponding detection efficiency is shown in Figure~\ref{fig:detectionEfficiency}, with a lowest measured value of \qty{91.6 +- 0.5}{\percent}. This is lower than for comparable sensors. This is lower than for comparable sensors with a more conventional readout scheme. Incorrectly decoded events that pass the event filter may contribute to this, and improvements to their rejection are under investigation.

\section{Summary}
Extensive laboratory and beam testing reveal the potential but also the limitations of the MOST. Among the design features explored, power gating to preserve yield, as adopted for the MOSAIX, and reverse biasing via a front-end voltage shift work as expected. The asynchronous readout architecture showed an unexpected linear scaling of delay and jitter with readout path length, which is yet to be understood. Other open issues are the degraded detection efficiency and the decoding of the readout waveform, for which improvements are ongoing.



\bibliographystyle{JHEP}
\bibliography{biblio.bib}






\end{document}

%% file: authors.tex
\author[a,b]{I. Hobus}

\collaboration[c]{on behalf of the ALICE collaboration}

\affiliation[a]{Nikhef, Amsterdam, The Netherlands}
\affiliation[b]{University of Amsterdam, Amsterdam, The Netherlands}

\emailAdd{isish@nikhef.nl}